\documentclass[10pt]{article}
\usepackage{amsmath,amssymb,amsfonts}
\usepackage[letterpaper]{geometry}
\usepackage{hicss}
\usepackage{times}
\usepackage[none]{hyphenat}
\usepackage{url}
\usepackage{latexsym}
\usepackage{minted}
\usepackage{indentfirst}
\usepackage{graphicx}
\graphicspath{{figs/}}
\usepackage[
    style=apa,
  ]{biblatex}

\usepackage{acronym}
\usepackage{booktabs}
\usepackage{siunitx}
\usepackage{comment}

\usepackage{hyperref}
\hypersetup{
    colorlinks=true,
    citecolor=green,
    filecolor=black,
    linkcolor=red,
    urlcolor=blue
}
\usepackage{cleveref}

\acrodef{acpf}[ACPF]{alternating current power flow}
\acrodef{acopf}[ACOPF]{alternating current optimal power flow}
\acrodef{bdf}[BDF]{backward differentiation formula}
\acrodefplural{bdf}[BDF]{backward differentiation formulae}
\acrodef{scacopf}[SC ACOPF]{security-constrained alternating current optimal power flow}
\acrodef{cpu}[CPU]{central processing unit}
\acrodefplural{cpu}[CPUs]{central processing units}
\acrodef{dae}[DAE]{differential algebraic equation}
\acrodefplural{dae}[DAEs]{differential algebraic equations}
\acrodef{emt}[EMT]{electromagnetic transient}
\acrodef{exago}[ExaGO]{Exascale Grid Optimization Toolkit}
\acrodef{gpu}[GPU]{graphical processing unit}
\acrodefplural{gpu}[GPUs]{graphical processing units}
\acrodef{gcd}[GCD]{graphics compute die}
\acrodefplural{gcd}[GCDs]{graphics compute dies}
\acrodef{hpc}[HPC]{high performance computing}
\acrodef{ibr}[IBc]{inverter based resource}
\acrodefplural{ibr}[IBRs]{inverter based resources}
\acrodef{nlr}[NLR]{National Laboratory of the Rockies}
\acrodef{pwm}[PWM]{pulse-width modulation}
\acrodef{simd}[SIMD]{single-instruction multiple-data}
\acrodef{simt}[SIMT]{single-instruction multiple-thread}
\acrodef{uc}[UC]{unit commitment}
\acrodefplural{uc}[UCs]{unit commitments}
\acrodef{dduc}[DDUC]{data-driven unit commitment }
\acrodef{sc}[S.C.]{South Carolina}

\newcommand{\R}{\mathbb{R}}

\title{GridKit: Practical Modeling of Large Power Systems \\for Adaptive Time Step Integration}

\author{Luke Lowery \\
Texas A\&M University \\
{\underline{ lukel@tamu.edu}} \\ \\
Nicholson Koukpaizan\\
Oak Ridge National Laboratory \\
{\underline{ koukpaizannk@ornl.gov} } \\  \\
Adam Birchfield \\
Texas A\&M University \\
{\underline{abirchfield@tamu.edu} } \\  \And
Bart Szymanowski \\
Texas A\&M University \\
{\underline{ bszymanowski@tamu.edu} } \\ \\
Kaleb Brunhoeber\\
Oak Ridge National Laboratory \\
{\underline{ brunhoeberkx@ornl.gov} } \\ \\
Slaven Peles\\
Oak Ridge National Laboratory \\
{\underline{ peless@ornl.gov} } \\ \And
Jongoh Baek \\
Texas A\&M University \\
{\underline{ jongoh@tamu.edu} } \\ \\
Philip Fackler\\
Oak Ridge National Laboratory \\
{\underline{ facklerpw@ornl.gov} } \\
}

\date{}

\begin{document}
\maketitle
\begin{abstract} 
Transients on the time scale of inverter-based controls are of interest as the grid experiences a rapid growth of large loads. As a consequence, the wider frequency bandwidth in transient simulations exposes a broad range of dynamics that scale poorly with fixed timestep integration methods. In this work, we demonstrate that off-the-shelf numerical integrators, such as IDA from SUNDIALS \ac{hpc} library, can accelerate phasor dynamics simulations for large power systems using the proposed methods. We develop a practical, scalable approach to adaptive timestep simulation via smoothed phasor dynamics models compatible with continuous nonlinear numerical integrators. Validation against PowerWorld on synthetic test cases such as WECC240 and ACTIVSg2000 confirms the correctness of the implementation. Using a solver-agnostic system model and an extensible, component-based approach, we demonstrate that the proposed methods achieve significant performance gains compared to commercial tools.\footnote{This manuscript has been authored by UT-Battelle, LLC, under contract DE-AC05-00OR22725 with the US Department of Energy (DOE). The US government retains and the publisher, by accepting the work for publication, acknowledges that the US government retains a non-exclusive, paid-up, irrevocable, world-wide license to publish or reproduce the submitted manuscript version of this work, or allow others to do so, for US government purposes. DOE will provide public access to these results of federally sponsored research in accordance with the DOE Public Access Plan (https://energy.gov/doe-public-access-plan).}
\end{abstract}

\subsubsection*{Keywords:}

transient stability, adaptive timestep, smooth limits, large power systems.

\section{Introduction}
\label{sec:intro}

Recent shifts in energy consumption and generation have made time-domain modeling orders of magnitude more difficult, due in part to large, fast-ramping loads such as data centers and the growth of non-dispatchable \acp{ibr}. The rate at which these are being introduced to the grid is greater and with more complexity and variability than conventional generation \parencite{gu2023power, subotic2024universal, hiskins2006sensitivity, mourinho2023impact, arnold2023adaptive}. This rapid deployment can contribute to reduced system reliability if operators cannot appropriately respond to the system's failure modes \parencite{entsoe2026iberian,overbye2023electric}.

% This part is already really strong
Electromechanical dynamics of synchronous machines have driven much of the historical need for dynamic modeling of power systems. For many decades, these challenges in industry have been addressed primarily through reduced-order modeling and by running sequential, fixed timestep, and computationally intensive numerical integrations using industry-standard simulation software \parencite{hatziargyriou2021definition, subedi2021emt, li2024impact}. As modern systems grow in complexity and scale, there are active efforts in the literature to accelerate time-domain modeling by revisiting fundamental modeling assumptions \parencite{lara-PSD-2024}. 

The demand to simulate increasingly large and complex systems in a practical, scalable way motivates this paper. In this work, we formulate large power system models in a solver-agnostic framework to leverage modern advances in computing and nonlinear numeric integration using the SUNDIALS library \parencite{gardner2022sundials}. Through practical representations of state-of-the-art models, we demonstrate how wide-band, nonlinear dynamic simulation of large power systems can be accelerated using adaptive timestep integration.

\subsection{Background}
\label{subsec:background}

% Fixed Step
Inexpensive fixed-step numerical integration methods have dominated power systems simulations for decades, being relatively easy to implement on early workstation computers. Despite the method's success, using the same timestep for the entire simulation constrains the system to the time scale of the governing equations. Fixed timestep methods lack local truncation error controls, and if the \textit{a priori} chosen timestep is too large, the simulation can yield inaccurate results or fail to converge.

% Partitioning/EMT and Co-Simulation 
System partitioning is used throughout the literature, typically by partitioning substations into geospatial regions that are established \textit{a priori}. Partitioned networks offer operational benefits in addition to practical benefits for high-fidelity EMT simulations \parencite{thapa2023plug}. Co-simulation methods accelerate integration using network partitions \parencite{subedi2021emt, dp-interface2018}, modeling each region or interface using a different signal regime (distributed- or lumped-parameter EMT, dynamic phasors, quasi-static phasors, etc.). The regime is typically chosen based on proximity to the simulated disturbance and data availability. Despite its popularity, there are many open research questions regarding the convergence, implementation, and interface choice for fixed timestep co-simulation methods. There is also active work in multi-rate methods \parencite{da2026multirate}. 

For most established tools, incorporating adaptive numerical integration is typically infeasible. Component models such as the resistive companion \parencite{alexander2008circuits} are intrinsically designed for fixed timestep methods and are highly optimized for performance on legacy hardware. This optimization typically involves embedding a numerical integration scheme in the component models within the simulation environment, which means there is little that can be done to change the simulation method short of rewriting the entire component model library. Furthermore, non-differentiable functions are routinely used in the governing equations of phasor dynamics: anti-windup integration limiters, Type I and Type II dead-bands, piecewise-linear lookup functions, saturation curves, and other common controls form a discontinuous system which is nontrivial to traverse.

Despite these modeling concerns, adaptive time-stepping is not incompatible with practical dynamic models. Power system simulation frameworks such as \textit{PowerSimulationDynamics.jl} \parencite{lara-PSD-2024} and \parencite{mirz2019dpsim} use adaptive stepping via the SUNDIALS library. However, the authors retain the piecewise model definitions. This can cause poor numerical conditioning of the local truncation error and fail to convergence as a result. Component-based frameworks such as ANDES \parencite{andes_2021} use component-based modeling, but do not leverage integrators such as SUNDIALS. Event-driven simulation models, however, incur higher time complexity when states encounter discontinuities. In a system with many such surfaces distributed across exciters, governors, and inverter controllers, these contractions superimpose, and the integrator advances slowly through switching transients where it would otherwise take long steps through the smooth portion of the trajectory. Therefore, power system models that seek to realize the full benefits of adaptive time-stepping must be revisited.

\subsection{Novel Contributions}
\label{subsec:novel}

This paper proposes a modern modeling approach, implemented in the GridKit library \parencite{peles2025gridkit}. Our novel contributions are:
\begin{itemize}
    \item The formulation of smooth approximations of a wide range of piecewise and discontinuous power system phasor dynamic models, permitting off-the-shelf adaptive integrators to scale to large power systems.
    \item Characterization of how the fidelity of the smooth approximations impacts the
accuracy and runtime on multiple test cases in the literature; a 10x speedup over a commercial tool is demonstrated for a large case with high validation precision.
    \item A demonstration of our approach within an open-source solver-agnostic modeling framework compatible with a wide range of numerical integrators. 
\end{itemize}

In \cref{sec:adaptive}, we provide an overview of adaptive numerical integration methods and our modeling approach. Our software stack, hardware, and test cases are described in \cref{sec:experiment}. We describe the approach we used to verify our results in \cref{sec:verification}. The results of the paper are described and discussed in \cref{sec:results}, followed by a summary of the accomplishments and future research in \cref{sec:conclusion}.

\section{Adaptive-step Numerical Integration}
\label{sec:adaptive}

Phasor-domain dynamic models are typically cast as \acp{dae}. Dynamics of electrical machines and the control devices are represented by differential equations, while current balance is modeled by algebraic constraints (i.e.~Kirchhoff's Current Law). A general representation of \acp{dae} is given in implicit form as
\begin{equation}
    \label{eq:dae-form}
    \begin{aligned}
        0&=F(\dot{x},x,t)
    \end{aligned}
\end{equation}
where $F: \R^n\times[0,\infty) \to \R^n$ is the residual function, $x \in \R^n$ is the solution vector, $t \geq 0$ is time parameter, and $n$ is the number of governing equations. 

A simple approach to solve (\ref{eq:dae-form}) is to divide the simulation time into a number of equal timesteps of length $h$ and then use a method like \acp{bdf}, first proposed in \cite{gear1984bdf}. At each timestep, solution derivatives $\dot x$ in (\ref{eq:dae-form}) are replaced with a \ac{bdf} $\dot x \to \alpha x + \beta$. Here $\alpha > 0$ is a scalar inverse proportional to the integration step size, and $\beta \in \R^n$ is a vector that is computed from values of $x$ at earlier steps. 
Then, at each timestep, a nonlinear system
\begin{equation}
  \tilde F(x) \equiv F(\alpha x + \beta,x,t) = 0. \label{eq:DAE_discretized}
\end{equation}
is solved for $x$. Solving (\ref{eq:DAE_discretized}) typically requires providing its Jacobian to the solver
\begin{equation}
    \label{eq:dae-jacobian}
    \begin{aligned}
        J &=
        \dfrac{\partial F}{\partial x} 
        + \alpha \dfrac{\partial F}{\partial \dot x}.
    \end{aligned}
\end{equation}
The simplest \ac{bdf} is backward Euler formula
\begin{equation}
 \dot x(t) \simeq \frac{x(t)-x(t-h)}{h}. \label{eq:backward_Euler}
\end{equation}

In this case $\alpha=1/h$ and $\beta=-x(t-h)/h$. Higher-order formulae include solutions from several prior steps. For adaptive integration step methods, coefficients in backward differentiation 
formulae must recomputed whenever the step size $h$ changes.

There are many other methods for solving \acp{dae} including variants of the Runge-Kutta method. For a comprehensive overview of numerical integration techniques for \acp{dae} interested reader should consult, for example, \cite{wanner1996solving}.

\subsection{Component-based Modeling}

Power systems models are heterogeneous and highly irregular. To manage this complexity and automatically assemble system governing equations, different component-based modeling methods have been devised \parencite{alexander2008circuits}. The idea behind a component-based approach is to identify component models (e.g.~generators, loads) and define coupling rules between them. The coupling rules in power systems are generally based on Kirchhoff's (or other conservation) laws that are additive in nature. Variables $x^{[c]}$ entering equations of a single component can be separated into component internal variables $y^{[c]}$ that enter only equations of component $c$ and coupling variables $w^{[c]}$ that enter equations of component $c$ and possibly other components connected to the same bus $b$. In our notation $w^{[c]}$ can be variables from multiple buses. Variables associated with a specific bus $b$ are denoted as $w^{\langle b \rangle}$. We can then write single-component equations as
\begin{subequations}
    \label{eq:component-dae}
    \begin{align}
        & f^{[c]}(\dot y^{[c]}, y^{[c]}, w^{[c]}) = 0, \label{eq:component-dae-internal}\\
        & h^{[b,c]}(y^{[c]}, w^{[c]})\quad \forall b\in \mathcal{B}_c, \label{eq:component-coupling}
    \end{align}
\end{subequations}
where (\ref{eq:component-dae-internal}) are component internal equations, (\ref{eq:component-coupling}) are component coupling terms that enter coupling equations, and $\mathcal{B}_c$ is the set of all buses to which component $c$ is connected. In phasor dynamics, $w^{[c]}$ are typically the voltages of buses to which component $c$ is connected, and $h^{[b,c]}$ are injection currents from component $c$ into bus $b$. The system equations are assembled by combining all internal equations (\ref{eq:system-dae-dynamics}) and summing up coupling terms at each bus $b$ to form coupling equations (\ref{eq:system-dae-constraint}): 
\begin{subequations}
    \label{eq:system-dae}
    \begin{align}
        \label{eq:system-dae-dynamics}
        f^{[c]}(\dot y^{[c]}, y^{[c]}, w^{[c]}) = 0, &\quad c = 1,\dots, N, \\
        \label{eq:system-dae-constraint}
         h^{\langle b \rangle} \equiv \sum_{c\in \mathcal{C}_b} h^{[b,c]} = 0, &\quad b = 1,\dots, M.
    \end{align}
\end{subequations}

Here $N$ is the number of components, $M$ is the number of buses, and $\mathcal{C}_b$ is the set of all components connected to the bus $b$. In phasor-domain dynamics, (\ref{eq:system-dae-dynamics}) typically represents the dynamics of electrical machines and their control devices, while (\ref{eq:system-dae-constraint}) are current- or power-balance equations. By denoting $f=(f^{[1]},\ldots , f^{[N]})$, $h=(h^{\langle 1\rangle},\ldots , h^{\langle M\rangle})$, $y=(y^{[1]},\ldots , y^{[N]})$, $w=(w^{\langle 1\rangle},\ldots , w^{\langle M\rangle})$,  $F=(f,h)$ and $x=(y,w)$ one can observe that (\ref{eq:system-dae}) is just a special case of (\ref{eq:dae-form}).

\subsection{Revisiting Fixed-step Numerical Integration}
\label{subsec:fixed-step}

Fixed-timestep numerical integration methods have been dominant in phasor dynamics simulations because of their relatively straightforward and highly optimized implementations. Consider the following example where we assume that the dynamics (\ref{eq:system-dae-dynamics}) can be modeled in an explicit form (see e.g.~\cite{milano2010power} and references therein):
\begin{equation}
    \label{eq:system-dae-dynamics-semiexplicit}
    \dot y^{[c]} = \tilde f^{[c]}(y^{[c]}, w^{[c]}), ~~\quad c = 1,\dots, N, %\\
\end{equation}
By using a fixed timestep $h$ with an \textit{explicit} numerical integration scheme, such as forward Euler
\begin{equation}
 \dot x(t) \simeq \frac{x(t+h)-x(t)}{h}, \label{eq:forward_Euler}
\end{equation}
and substituting it in (\ref{eq:system-dae-dynamics-semiexplicit}), the time-stepping assumes a simple form
\begin{equation}
    \label{eq:system-dae-dynamics-timestep}
    y^{[c]}_{t+1} = y^{[c]}_{t} + h\tilde f^{[c]}(y^{[c]}_t, w^{[c]}_t), ~~\quad c = 1,\dots, N,
\end{equation}
where subscript $t$ now indicates a discrete time step rather than a continuous time parameter. With this approach, $y_{t+1}$ is computed from (\ref{eq:system-dae-dynamics-timestep}) and substituted into (\ref{eq:system-dae-constraint}) to obtain a smaller nonlinear problem that needs to be solved at each time step than is the case in (\ref{eq:DAE_discretized}):
\begin{equation}\label{eq:system-dae-constraint-timestep}
    \sum_{c\in \mathcal{C}_b} \tilde h^{[b,c]}(w^{[c]}) = 0, \quad b = 1,\dots, M.
\end{equation}
Since equations for different components $c$ in (\ref{eq:system-dae-dynamics-semiexplicit}) are decoupled, discretization can be, and often is, implemented at the component level, so (\ref{eq:component-dae-internal}) becomes
\begin{equation}
    \dot y^{[c]}_{t+1} = \tilde f^{[c]}(y^{[c]}_t, w^{[c]}_t), \label{eq:component-dae-internal-timestep}
\end{equation}
Embedding numerical integration formulae within components helps implement the overall numerical method in an efficient fashion. With these approximations, the outer time-stepping loop only calls components to evaluate $y^{[c]}_{t+1}$, and then substitutes those values into (\ref{eq:system-dae-constraint}) to form a nonlinear system (\ref{eq:system-dae-constraint-timestep}) and solve it for $w^{[c]}$ at time step $t+1$.

The downside of this method is that the timestep needs to be short to prevent numerical errors when using explicit numerical integration methods. More importantly, embedding a numerical scheme in the components themselves limits how efficiently new numerical methods can be added to the simulator. Any such change would require rewriting the entire library of the component models developed for such a simulator.

Using a generic component model formulation, while it may limit some optimization avenues for the implementation, allows for the use of different numerical methods, including adaptive stepping, multi-rate stepping, and parallel computations. In this work, we used an adaptive-step IDA numerical integrator from the SUNDIALS library \parencite{gardner2022sundials} without any modifications.

We show that the adaptive step integrator can significantly outperform a highly optimized fixed-step implementation. However, the adaptive step algorithm requires functions defining the system of equations to be differentiable.

\subsection{Smooth Power Systems Models}
\label{subsec:smooth-models}

A motivating example of the modeling challenges faced by adaptive-step methods is that of the integral anti-windup limiters. Modeled using a piecewise differential equation \eqref{eq:antiwindup}, the unsaturated derivative, $f\in\mathbb{R}$, lower and upper limits $\ell, u \in \mathbb{R}$ characterize the state space of the anti-windup block. As the limits become active, the Jacobian of the parent model must be structurally recomputed, which can be computationally expensive.
\begin{equation}
    \label{eq:antiwindup}
    \begin{aligned}
        \dot{x}&=
        f\begin{cases}
            1 & \ell < x < u \\
            1 & x \le \ell \land f > 0 \\
            1 & x \ge u \land f < 0 \\
            0 & \text{else}
        \end{cases}
    \end{aligned}
\end{equation}

Our goal then is to find some indicator function $\phi:\mathbb{R}\times \mathbb{R}\to\mathbb{R}$ which smoothly maps the coordinates $(x,f)\to[0,1]$ to approximate the piecewise behavior over the state space \eqref{eq:antiwindup}. We can then multiply the unsaturated derivative $f$ by this indicator function \eqref{eq:antiwindup-smooth} to model the anti-windup limiter algebraically with sufficient accuracy.
\begin{equation}
    \label{eq:antiwindup-smooth}
    \begin{aligned}
        \dot{x} \approx\phi(x,f)f
    \end{aligned}
\end{equation}

Functions such as $\phi$ can be constructed from the following \textit{primitive functions} \eqref{eq:primitives}, which are designed to construct piecewise-equation models such as saturation, dead bands, rate limiters, or other state-space discretizations. Let $\sigma:\mathbb{R}\to\{0,1\}$ be the discontinuous step function, let $\rho:\mathbb{R}\to[0,\infty)$ be the ramp function (ReLU), and let $q:\mathbb{R}\to[0,\infty)$ be the quadratic ramp function.
\begin{subequations}
    \label{eq:primitives}
    \begin{align}
        \sigma(x) &\approx
        \begin{cases}
            0 & x \le 0 \\
            1 & x > 0
        \end{cases}  
        \label{eq:prim-step}\\
        \rho(x)   &\approx \begin{cases}
            0 & x \le 0 \\
            x & x > 0
        \end{cases}  
        \label{eq:prim-ramp}\\
        q(x)      &\approx \begin{cases}
            0 & x \le 0 \\
            x^2 & x > 0
        \end{cases}  
        \label{eq:prim-qramp}
    \end{align}
\end{subequations}

Smooth approximations of these functions are designed to preserve $C_2$ twice-differentiability. The numerical stability and complexity of the smoothed approximations \eqref{eq:primitive-smooth} must scale practically as the IDA invokes residual evaluations frequently. Furthermore, the \textit{scale} $\mu\in\mathbb{R}_+$ of the smoothed approximation must be conditioned to coordinate with IDA appropriately. The implementation of $\rho$ is a numerically stable form of the soft-plus function \eqref{eq:smooth-ramp}, and the implementation of $\sigma$ is mathematically equivalent to the \textit{logistic function} in a numerically stable form \eqref{eq:psmooth-step}. Similar functions are used in power electronics and other circuit-simulation contexts \parencite{sigmoid-power-electronics} to smooth time-domain discretizations, as opposed to state-space discretizations.
\begin{subequations}
    \label{eq:primitive-smooth}
    \begin{align}
        \sigma(x) 
            &= \dfrac{1}{2}
            \left(
                1+\tanh\left(\dfrac{\mu x}{2}\right)
            \right) 
            \label{eq:psmooth-step} \\
        \rho(x)  
            &= \dfrac{x+\lvert x\rvert}{2}
            +\dfrac{\ln(1+e^{-\mu\lvert x\rvert})}{\mu} 
            \label{eq:smooth-ramp}
    \end{align}
\end{subequations}

\begin{figure}
    \centering
    \includegraphics[width=1\linewidth]{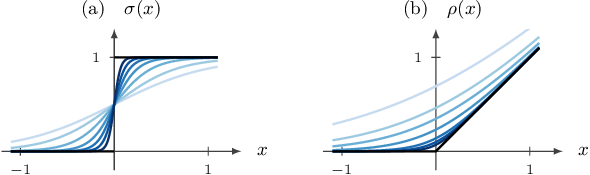}
    \caption{Primitive functions at varying scales.}
    \label{fig:primitive-plots}
\end{figure}

The smoothness of these primitive functions can be adjusted (Fig. \ref{fig:primitive-plots}) to approach the piecewise definitions, which impact how abruptly limits are engaged. The numerical conditioning of the Jacobian can be improved by adjusting the smoothness ($\mu$) to adequately model the time scale of the underlying behavior.
\begin{figure}[h]
    \centering
    \includegraphics[width=1\linewidth]{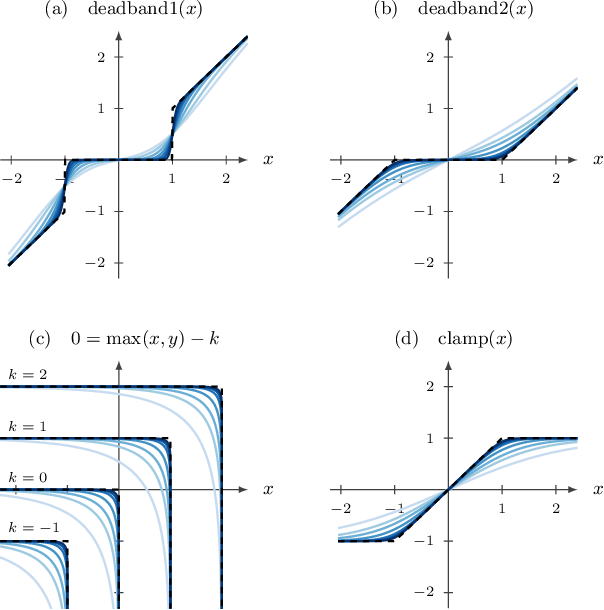}
    \caption{Derived functions at varying resolutions: (a) Type I and (b) Type II dead bands, (c) max function level sets, and (d) a clamping function.}
    \label{fig:placeholder}
\end{figure}

Using these function primitives, the indicator function $\phi$ for the anti-windup limiter \eqref{eq:antiwindup-smooth} can be constructed using shifted $\sigma$ functions. As the smoothness parameter $\mu\to\infty$ becomes large, \eqref{eq:smooth-ind} approaches the piecewise form in \eqref{eq:antiwindup}.
\begin{equation}
    \label{eq:smooth-ind}
    \begin{aligned}
        \phi(x,f) &= \sigma(x-\ell)\sigma(u-x) \\
                  &+\sigma(\ell-x)\,\sigma(f) \\
                  &+\sigma(x-u)\sigma(-f)
    \end{aligned}          
\end{equation}

This prompts the smoothing of other fundamental blocks \eqref{eq:func-piecewise} commonly found in machine, exciter, governor, and IBR models:
\begin{subequations}
    \label{eq:func-piecewise}
    \begin{align}
        \text{max}(x,y) &=
        \begin{cases}
            x & x > y \\
            y & x \le y
        \end{cases} 
        \label{eq:func-max}\\
        \text{clamp}(x;\ell,u) &=
        \begin{cases}
            \ell & x < \ell \\
            x & \ell \le x \le u \\
            u & x > u
        \end{cases} 
        \label{eq:func-clamp}\\
        \text{deadband1}(x;\ell,u)
        &=
        \begin{cases}
            x & x < \ell \\
            0 & \ell \le x \le u \\
            x & x > u
        \end{cases}
        \label{eq:func-db1}\\
        \text{deadband2}(x;\ell,u)
        &=
        \begin{cases}
            x-\ell & x < \ell \\
            0 & \ell \le x \le u \\
            x-u & x > u
        \end{cases}
        \label{eq:func-db2}
    \end{align}
\end{subequations}
These piecewise definitions can be smoothed indirectly by constructing these functions with the piecewise primitives \eqref{eq:primitives} and evaluating them numerically with the surrogate primitives \eqref{eq:primitive-smooth}. These constructions \eqref{eq:func-smooth} demonstrate the approach used to smooth the canonical definitions of piecewise models. 
\begin{subequations}
    \label{eq:func-smooth}
    \begin{align}
        \text{max}(x,y) 
            &= y+\rho(x-y) 
            \label{eq:smooth-max} \\
        \text{clamp}(x;\ell,u) 
            &= \ell+\rho(x-\ell)-\rho(x-u) 
            \label{eq:smooth-clamp} \\
        \text{deadband1}(x;\ell,u) 
            &= x\sigma(\ell-x)+ x\sigma(x-u)
            \label{eq:smooth-db1} \\
        \text{deadband2}(x;\ell,u) 
            &= \rho(x-u)-\rho(\ell-x) 
            \label{eq:smooth-db2}
    \end{align}
\end{subequations}

A surprising amount of discontinuous phasor dynamics models can be implemented with these functions, with the added benefit that the resolution can be blurred by tuning the $\mu$ parameter in the primitive functions \eqref{eq:primitive-smooth}. The functions designed in this section are used extensively in models for adaptive timestep integration, enabling the solver to navigate stiff regions of the state space without interruption.

\section{Experimental Setup}
\label{sec:experiment}

We used GridKit \parencite{peles2025gridkit} for our case studies. It is an open-source library, implemented in C++, that we have developed for dynamic simulations of power grids. Component models are implemented as sets of residual functions in the form of (\ref{eq:component-dae}), and we leverage automatic differentiation \parencite{moses2020enzyme} to compute their Jacobians. At runtime, GridKit assembles the system-level equations for user-provided networks (currently in \textit{json} format). The numerical integration interfaces are generic and modular, and we used the IDA numerical integrator from SUNDIALS \parencite{gardner2022sundials} in the present study. Parallelization and \ac{gpu}-acceleration techniques are not considered in this work, but these are part of GridKit's development roadmap, and we have designed the code with these in mind.

\subsection{Case Data}
\label{subsec:experiment-case}
Partially modified test cases are used as a surrogate for the referenced case data, as not all of the machine, exciter, or governor models are current supported in GridKit. Models such as \textit{GENCLS}, \textit{GENROU}, \textit{GENSAL}, \textit{REGCA}, \textit{IEEEST}, \textit{TGOV1}, \textit{GAST-PTI}, \textit{HYGOV}, \textit{IEEET1}, \textit{SEXS-PTI}, \textit{ESDC1A}, \textit{REECB}, \textit{REPCA}, and \textit{ZIP loads} are currently supported. For the purposes of the case study, loads are modeled as constant impedance at their respective buses. Should any load relay models be in the test cases, they were disabled for the purposes of validation.

Select cases (37-bus synthetic Hawaii, IEEE 39-bus New England, ACTIVSg200 synthetic Illinois, WECC 240-bus case, ACTIVSg2000 synthetic Texas) obtained from \textcite{birchfield2018power} and \textcite{wecc-240} are used to gauge the performance of the proposed framework against existing simulators. Transient contingency analysis is performed by simulating the system response to a bus fault at every bus in the system. %The metrics of the adaptive solver (IDA), such as the number of time steps, Jacobian evaluations, residual evaluations, and nonlinear iterations over the duration of the simulation, are recorded for each fault location to assess IDA's performance in each respective case. We use these measures to juxtapose the time complexity of adaptive and fixed timestep integration.

\subsection{Runtime Performance}
\label{subsec:runtime-perf}

Performance is evaluated and compared with an existing simulation tool (PowerWorld) to assess the implementation's time complexity. Performance benchmarks are collected on a system with 80 GB of physical RAM and the following CPU specifications: 12th Gen Intel(R) Core(TM) i9-12900K, 3200 MHz, 16 Cores, 24 Logical Processors.

Large test cases such as ACTIVSg2000 produce a significant amount of monitored signal output, which can quickly approach Gigabytes of uncompressed data with only a few fields recorded for each bus and generator. Performance comparisons do not include write latency of the output to account for this artifact of large power system cases. Run times are median process CPU times of seven trials, with monitoring disabled, and excluding model construction.

\section{Verification Methodology}
\label{sec:verification}

We verify the DAE implementations of the models and the adaptive-step integration by computing error measures \eqref{eq:error-formula}, where the matrices $\mathbf{X},\hat{\mathbf{X}}\in\mathbb{R}^{N\times T}$ are the reference solution of PowerWorld and simulated GridKit response, respectively.

The adaptive solution from IDA can be returned either interpolated or non-interpolated between the adaptive solution states. The polynomial-interpolated samples can approximate the nonlinear curvature of the system response, making a direct comparison against the fixed timestep solution feasible. Let $N$ be the number of signals in the response (e.g., number of buses), and $T$ be the duration of the simulation.
\begin{subequations}
    \label{eq:error-formula}
    \begin{align}
        \epsilon_{\mathrm{RMSE}}^\text{abs}
            &= \sqrt{\dfrac{\Delta t}{NT}}||\mathbf{X}-\hat{\mathbf{X}}||_F
            \label{eq:err-rmse}\\
        \epsilon_{\infty}^\text{rel}
            &= \dfrac{||\mathbf{X}-\hat{\mathbf{X}}||_\infty}{||\mathbf{X}||_\infty}
            \label{eq:err-inf}
    \end{align}
\end{subequations}

The infinity norm is similarly used by the authors \parencite{huang2024pi} in their error evaluations against a benchmark, comparing adaptive and fixed timestep simulations. These measures are selected to provide two perspectives on the error against the reference solution. 

\section{Results}
\label{sec:results}

\subsection{Simulated Bus Fault}
\label{subsec:results-bus-fault}

\begin{figure}
    \centering
    \includegraphics[width=0.95\linewidth]{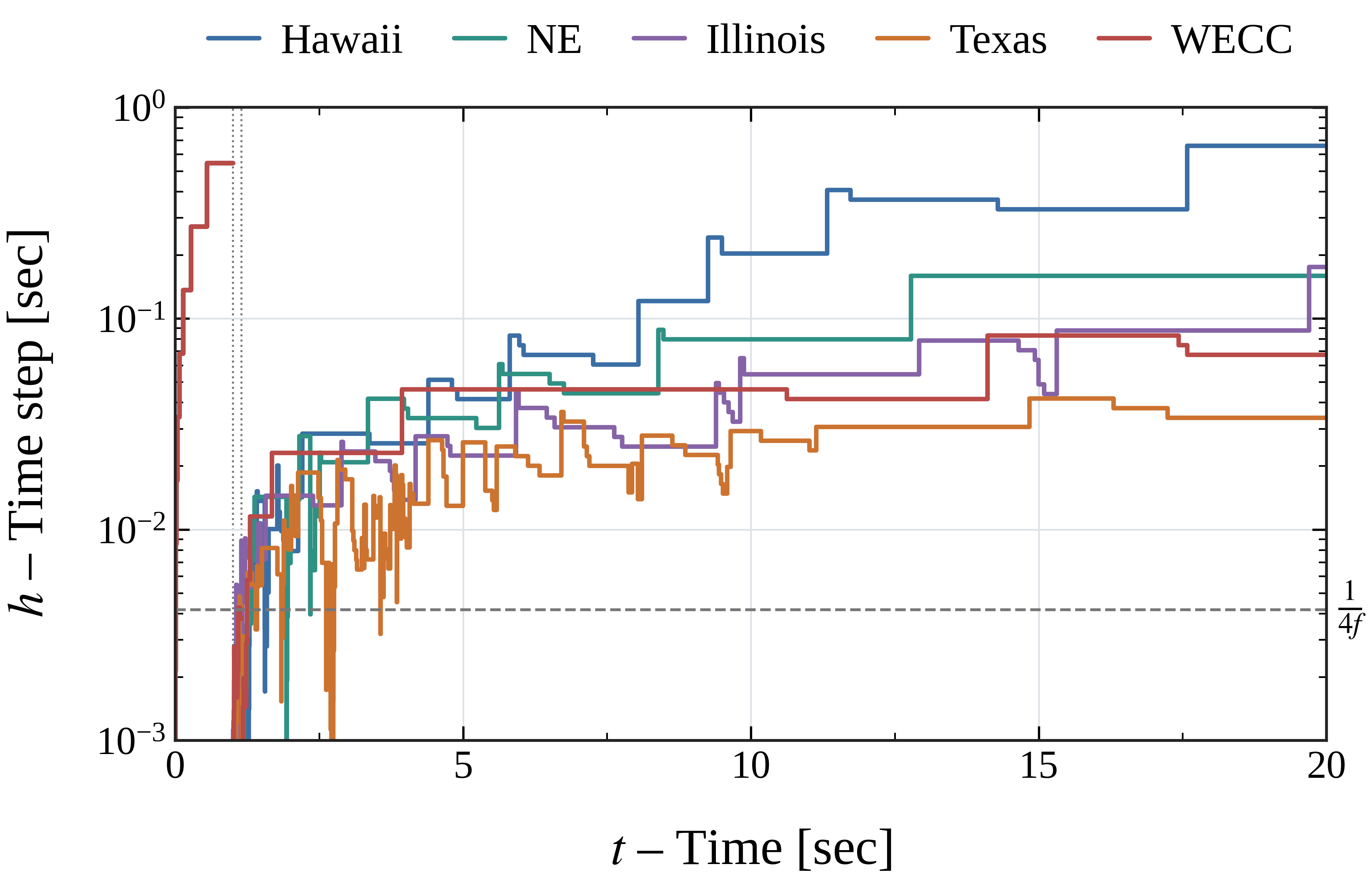}
    \caption{Timesteps taken by IDA for various cases in response to a bus fault and clear event.}
    \label{fig:sim-timesteps}
\end{figure}

A balanced three-phase fault with impedance $R=\qty{0}{pu}$ and $X=\qty{.01}{pu}$ is applied to a single bus at $t=\qty{1}{\s}$ and cleared at $t=\qty{1.15}{\s}$, then simulated to $t=\qty{20}{\s}$ for each test case.  We record the solution statistics from IDA to assess the implementation's adaptive timestep behavior (Fig. \ref{fig:sim-timesteps}).  During relatively slow or quasi-steady portions of the simulation, IDA increases the adaptive step size $h$. In contrast, near disturbance events, the solver sharply reduces the step size to resolve the fast transient response. This behavior demonstrates that the IDA solver concentrates computational effort only where high temporal resolution is required, avoiding small fixed timesteps throughout the entire simulation. 

\begin{figure}
    \centering
    \includegraphics[width=0.95\linewidth]{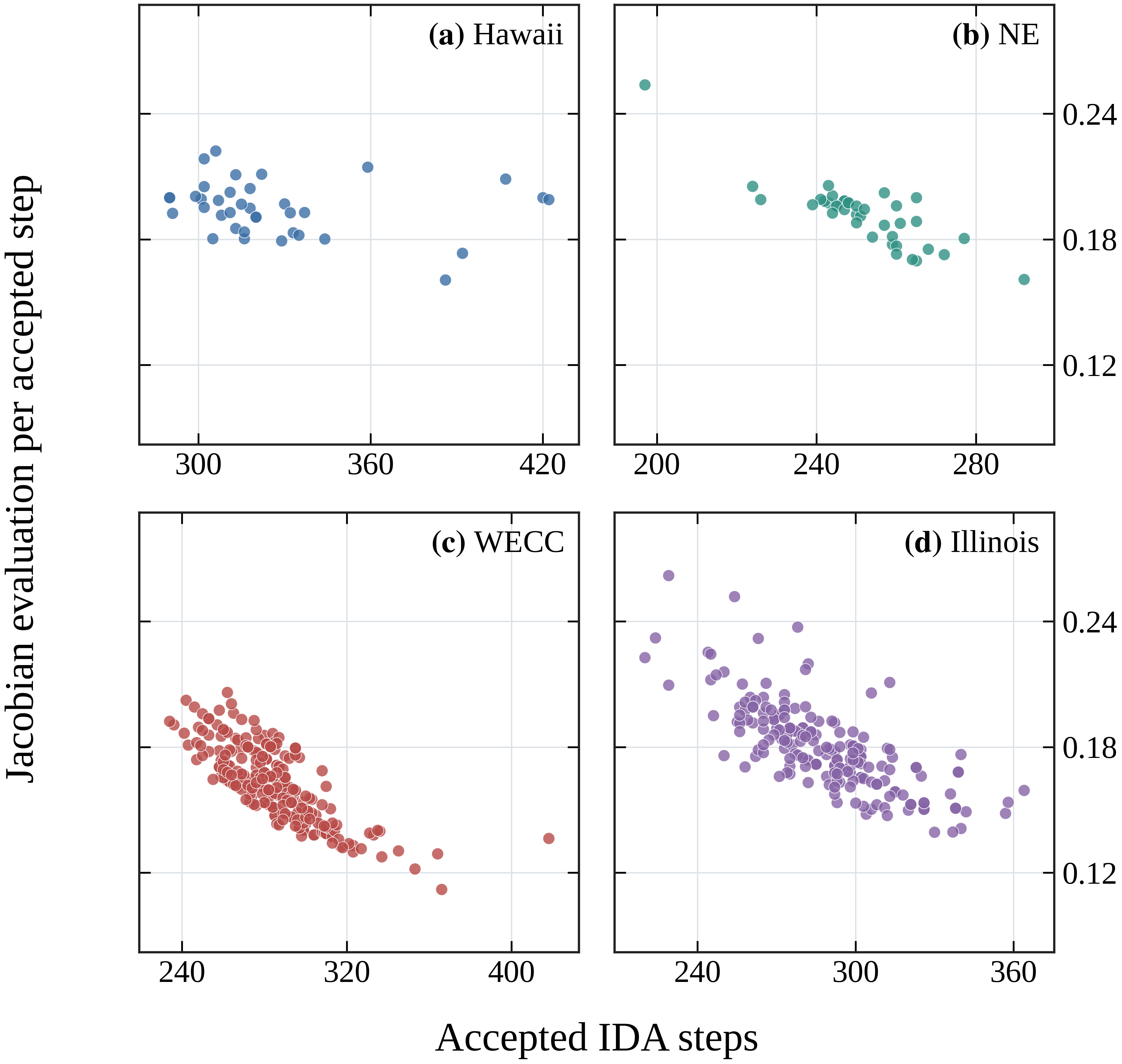}
    \caption{Solver effort for N-1 contingency analysis for each case. Each point represents a simulated bus fault, showing how many IDA steps the run took against the average Jacobian evaluations per step.}
    \label{fig:ida-stats-scatter}
\end{figure}

For all cases, we observe that the timestep $h$ used by the solver is smallest immediately after the fault, which is expected given the abrupt discontinuity. As the system stabilizes, the solver gradually transitions to using timesteps as large as $h=\qty{.1}{\s}$. This is an order of magnitude larger than the fixed quarter-cycle timestep used by PowerWorld. We then compare the time complexity of GridKit and PowerWorld over the duration of $t=\qty{10}{\s}$, recording the net runtime (Table \ref{tab:verification-errors}) and compute the relative speedup of the simulated bus fault response for each case.

\begin{table*}[!t]
\centering
    \caption{Runtimes, speedup, and validation error of GridKit against the PowerWorld reference solution.}
    \label{tab:verification-errors}
    \begin{tabular}{l rr rrr rr rr}
        \toprule
         & \multicolumn{2}{c}{Variables} & \multicolumn{2}{c}{Runtime (s)}
         & & \multicolumn{2}{c}{$\epsilon_{\mathrm{RMSE}}^\text{abs}$}
         & \multicolumn{2}{c}{$\epsilon_{\infty}^\text{rel}$} \\
        \cmidrule(lr){2-3} \cmidrule(lr){4-5} \cmidrule(lr){7-8} \cmidrule(lr){9-10}
        Case & Diff. & Alg. & PowerWorld & GridKit & Speedup & $\omega$ & $|V|$ & $\omega$ & $|V|$ \\
        \midrule
        IEEE N.E. & 180 & 266 & 6.969 & 0.011 & 615.0$\times$ & 8.52e-6 & 1.56e-4 & 5.78e-3 & 1.14e-3 \\
        Synth. Illinois & 400 & 482 & 4.032 & 0.029 & 137.6$\times$ & 5.82e-6 & 3.91e-5 & 4.08e-3 & 7.90e-4 \\
        Synth. Hawaii & 602 & 668 & 2.172 & 0.066 & 32.8$\times$ & 2.95e-5 & 2.16e-4 & 6.19e-3 & 4.44e-3 \\
        WECC & 1804 & 2451 & 4.375 & 0.115 & 38.1$\times$ & 9.26e-7 & 1.06e-5 & 5.70e-3 & 1.25e-4 \\
        Synth. Texas & 6056 & 8314 & 14.703 & 0.993 & 14.8$\times$ & 6.04e-6 & 1.91e-4 & 1.43e-2 & 3.12e-3 \\
        \bottomrule
    \end{tabular}
\end{table*}

\subsection{Transient Contingency Analysis}
\label{subsec:transient-ctg}

Here, we perform a transient contingency analysis by simulating the system's response to a fault at each bus for four of the test cases. We collect information from IDA to measure the computational workload for each test case and each contingency. The solution statistics of IDA for the full contingency analysis (Fig. \ref{fig:ida-stats-scatter}) include the average Jacobian evaluations per step and the total number of time steps.

\begin{figure}
    \centering
    \includegraphics[width=0.95\linewidth]{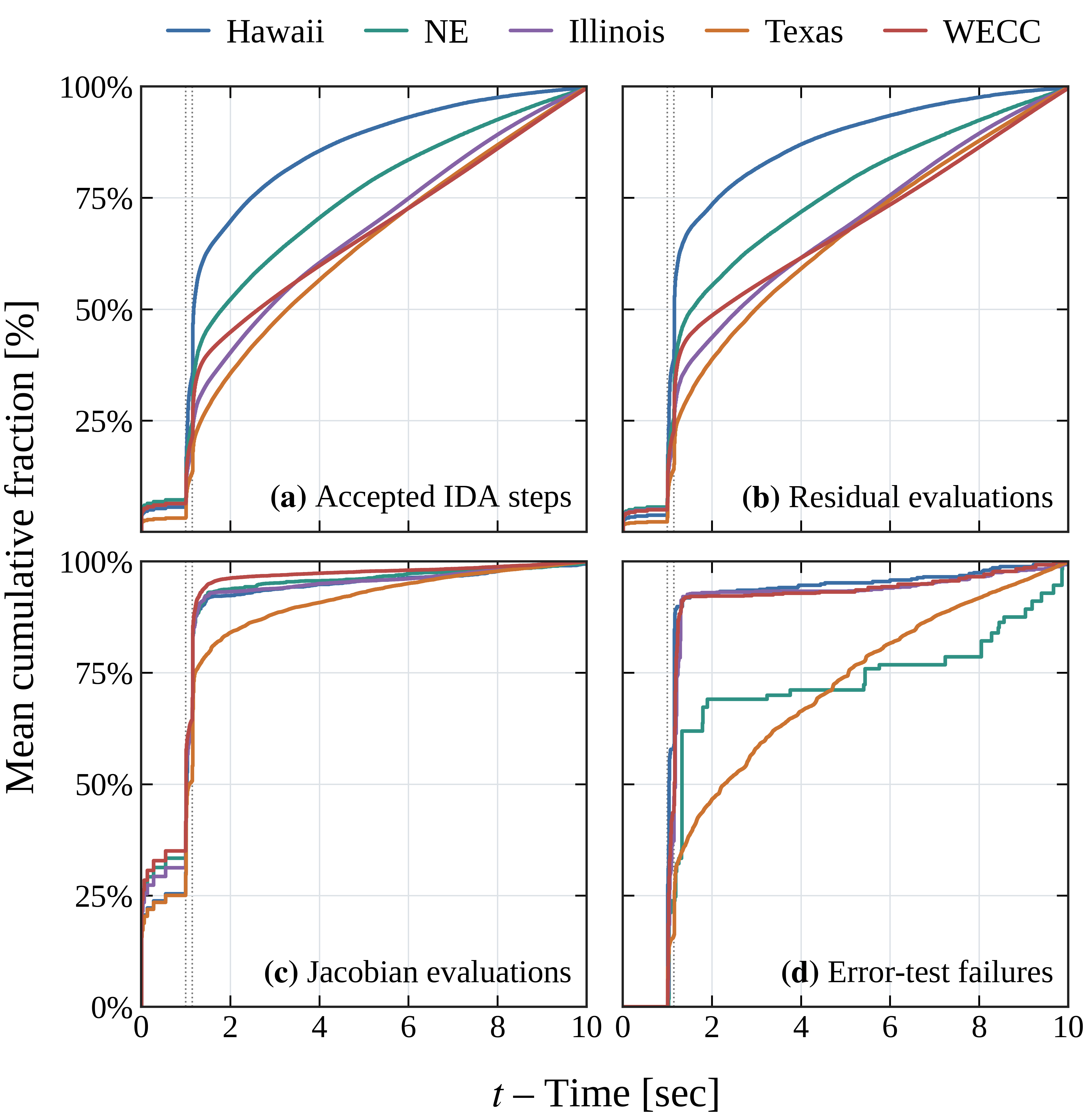}
    \caption{Internal IDA workload statistics for each simulated test case.}
    \label{fig:internal_workload}
\end{figure}

The resulting computational workload is measured by the total number of time steps, Jacobian evaluations, error-test failures, and residual model evaluations.  The counts are then normalized by the simulation's cumulative totals (Fig. \ref{fig:internal_workload}) and plotted as a function of simulation time to depict the solver's workload density.

Across all cases, stricter tolerances increased the amount of work the solver performs. The total number of time steps increases because the integrator must decrease the adaptive step size $h$ to satisfy the error tolerance. As a consequence, the quantity of residual evaluations increases due to more frequent calls to the system residual function. This provides a proxy measure of the transient simulation cost.

\begin{figure}
    \includegraphics[width=0.95\linewidth]{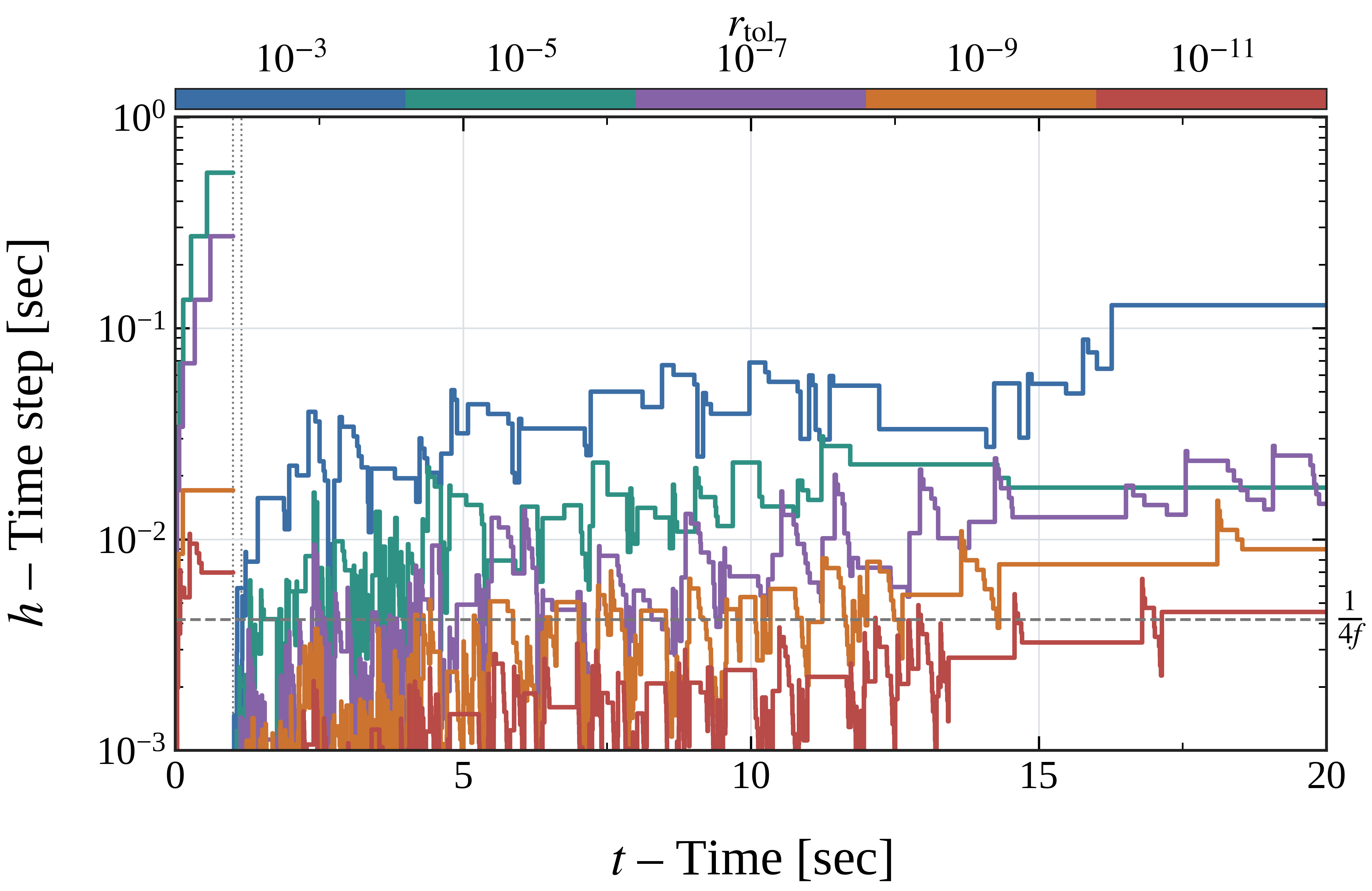}
    \caption{IDA time step $h$ for varying integration tolerances over time (ACTIVSg2000).}
    \label{fig:texas-tol-sweep}
\end{figure}

The Texas case provides a representative large-scale case illustrating the influence of solver tolerance $r_{tol}$ on the chosen internal timestep $h$. Increasing the relative solver tolerance of IDA decreases the average timestep used by the solver (Fig. \ref{fig:texas-tol-sweep}). Over the range of tolerances $r_{tol}\in[\qty{e-3},\qty{e-11}]$, the results show that the internal timestep $h$ will tend to be smaller with tighter tolerances. As the tolerance is tightened, the solver generally requires smaller timesteps, particularly during the disturbance interval and the subsequent recovery period, to satisfy the local truncation error control criteria. This demonstrates that the internal adaptive step sequence is strongly coupled not only to the system dynamics but also to the numerical accuracy requirements imposed on the solver.

Results show that IDA adapts its internal timestep size to both the system's transient behavior and the prescribed numerical tolerance. The adaptive strategy avoids unnecessarily small steps in slowly varying regions while automatically increasing computational effort near fast dynamic events or under stricter accuracy requirements. This behavior is essential for efficiently simulating large-scale transient grid models, in which the relevant time scales can vary significantly over the duration of a simulated disturbance.

\subsection{Model Verification}
\label{subsec:results-model-verif}

\begin{figure}
    \centering
    \includegraphics[width=\linewidth]{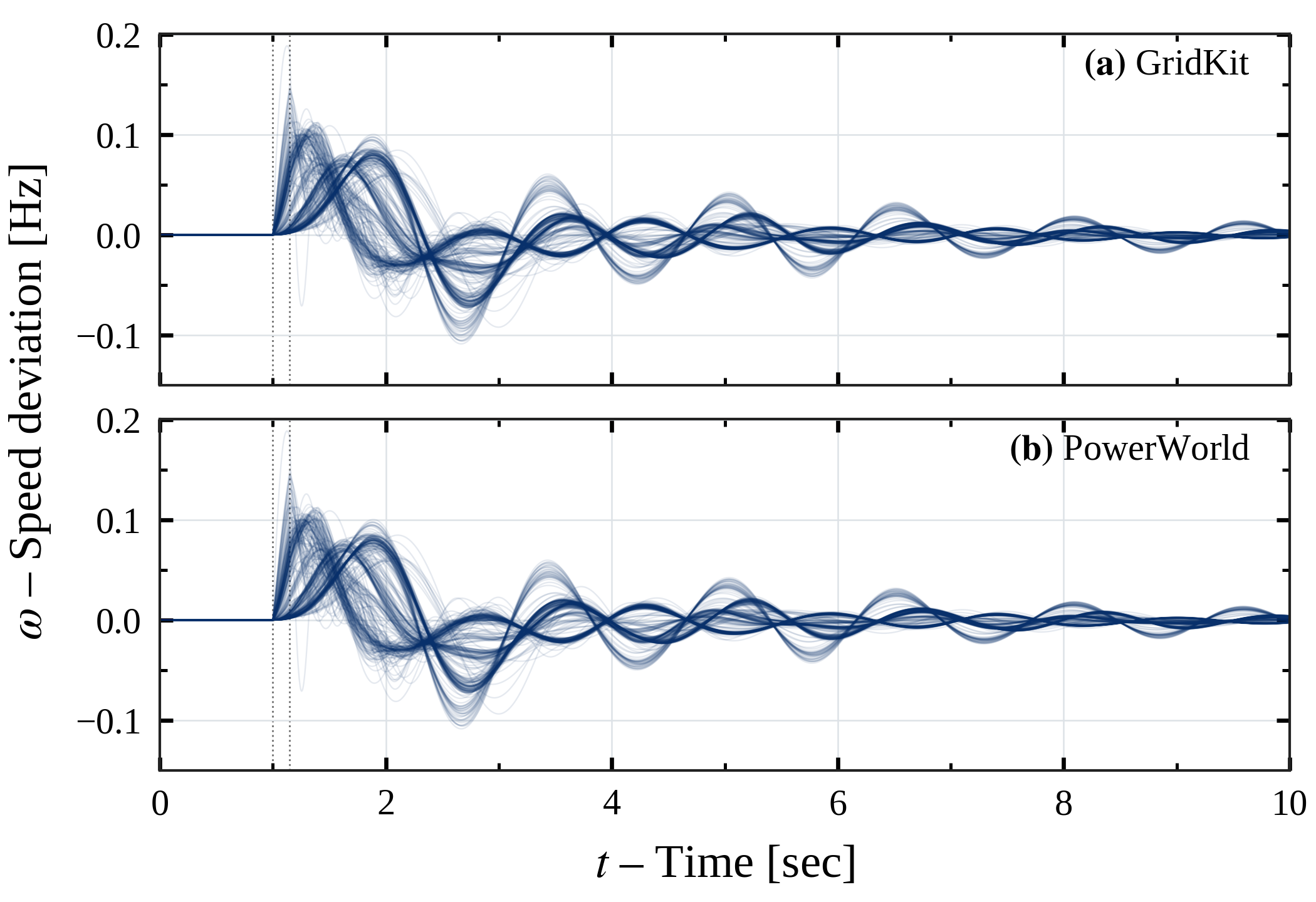}
    \caption{ACTIVSg2000 transient response simulated in (a) GridKit and (b) PowerWorld.}
    \label{fig:validation-example}
\end{figure}

Simulation results gathered from GridKit were compared against those from PowerWorld for model validation. This comparison was conducted using the same case, modeled identically in both applications. The time-domain impulse response of the machines (Fig. \ref{fig:validation-example}) is subjected to the fault described in \cref{subsec:results-bus-fault}.  The error (Table \ref{tab:verification-errors}) is computed using the measures discussed in \cref{sec:verification}.

\begin{figure}
    \centering
    \includegraphics[width=\linewidth]{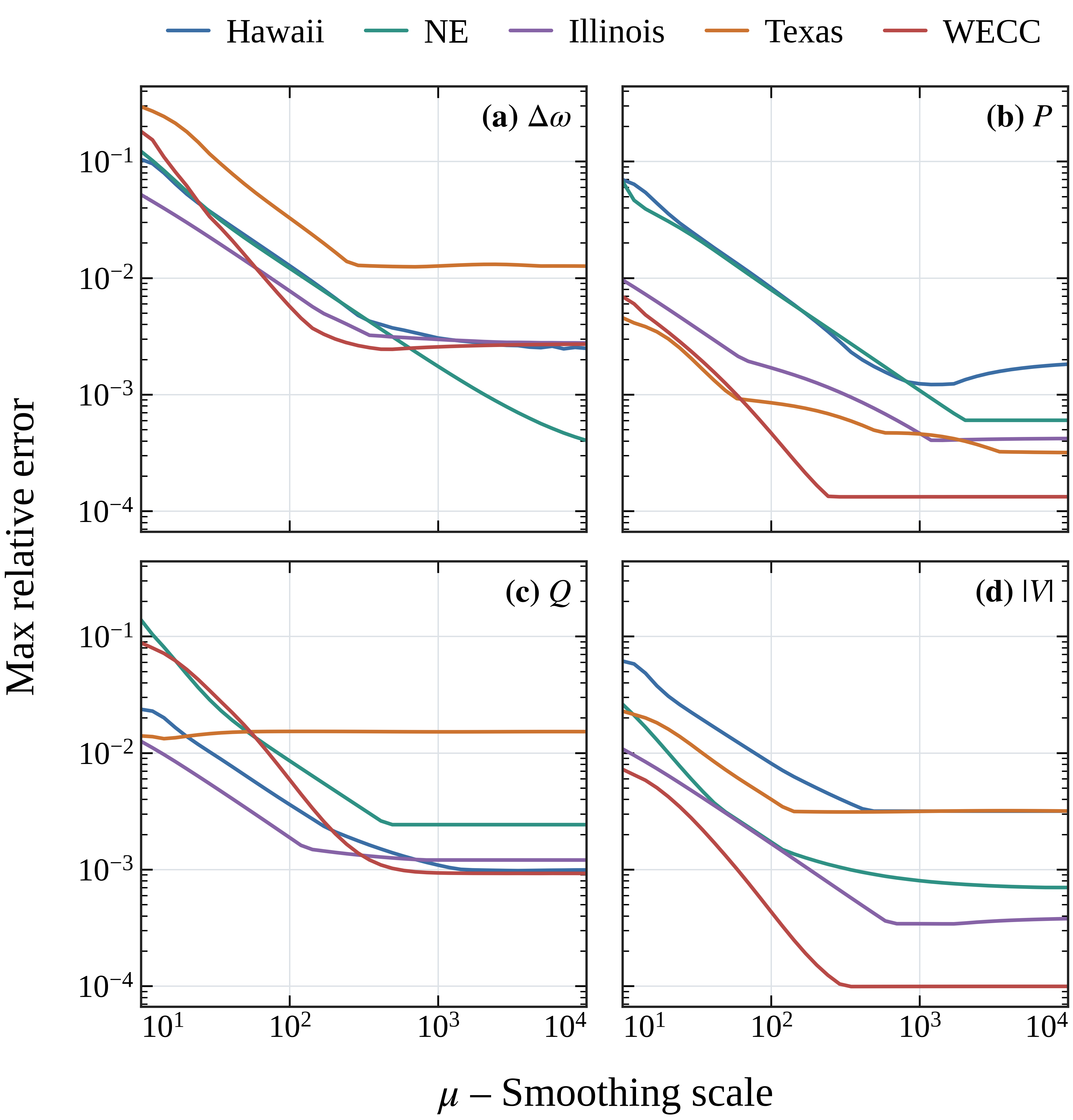}
    \caption{Error of the simulated response against the reference response as a function of the smoothing parameter $\mu$.}
    \label{fig:mu-smooth-sweep}
\end{figure}

\begin{figure}
    \centering
    \includegraphics[width=\linewidth]{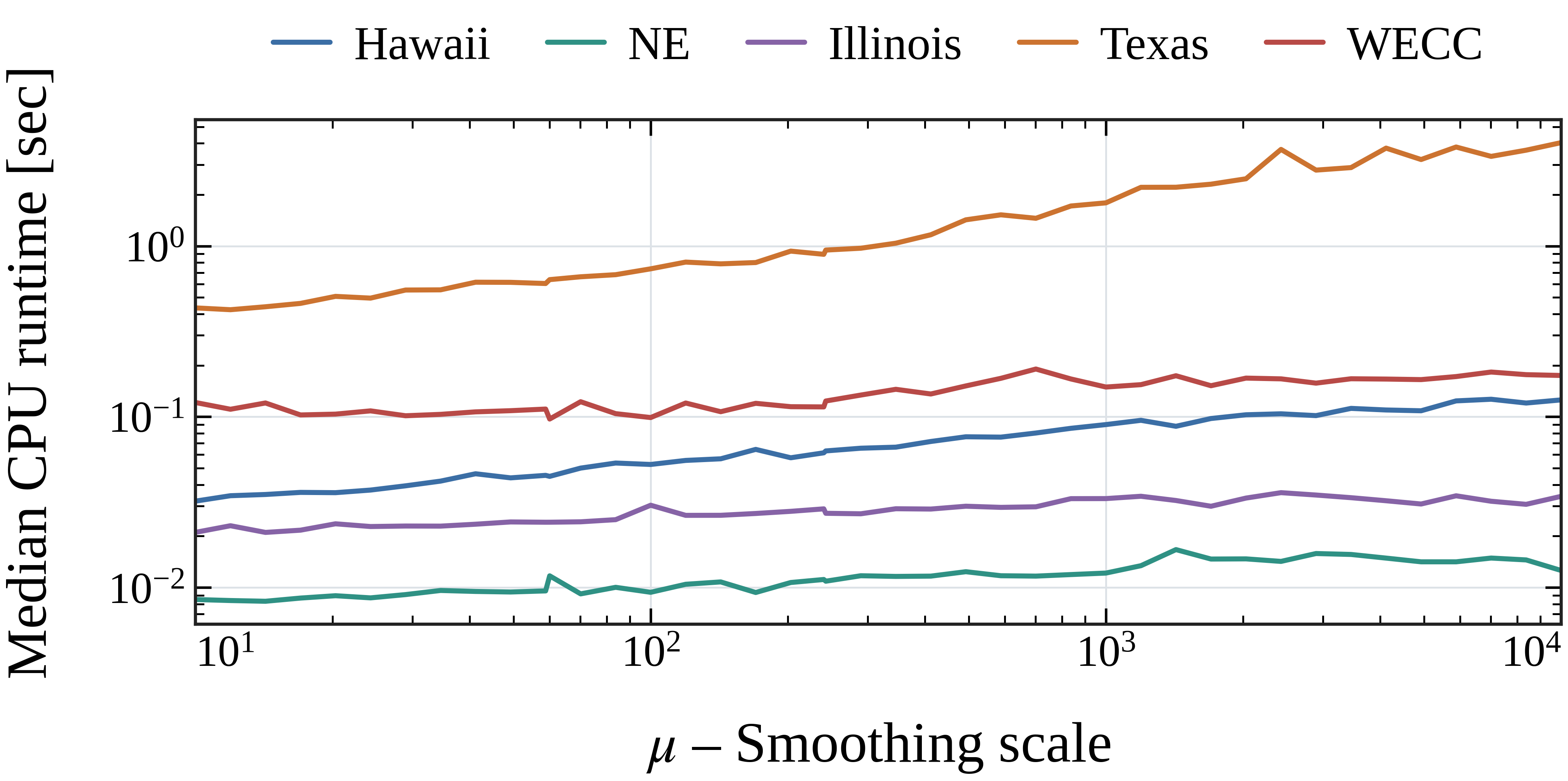}
    \caption{Runtime of the simulated response as a function of the smoothing parameter $\mu$.}
    \label{fig:mu-smooth-runtime}
\end{figure}

Lastly, we compute the validation error as a function of $\mu$ (see \cref{subsec:smooth-models}). Observe that the validation error (Fig. \ref{fig:mu-smooth-sweep}) hits a knee around $ \mu\approx\qty{240}{} $, which corresponds to the quarter-cycle time step of the reference solution $4f_0$.  This is expected, as changing the smoothness $\mu$ beyond the timestep of the reference solution cannot reduce error, as the fixed timestep solution is frame-bound. The runtime of the simulation (Fig. \ref{fig:mu-smooth-runtime}) grows almost linearly with respect to $\mu$. Considering the error and runtime together, there is no utility for values of $\mu$ past the threshold of precision. The optimal choice of parameter $\mu$ given the accuracy and runtime trade-off remains a topic of interest in future research.

\section{Conclusions}
\label{sec:conclusion}

Smooth modeling of piecewise differential equations demonstrates an encouraging and practical avenue for achieving competitive runtime performance in large phasor dynamics simulations. A tunable measure of smoothness provides a desirable modeling trade-off: the ability to gradually reduce the simulation's resolution in exchange for reduced runtime. 

Compared with fixed timestep solvers, we demonstrate that adaptive timestep integration can reduce runtime by an order of magnitude over existing commercial solvers, even with our experimental, unoptimized implementation in GridKit. Short timescales of inverter dynamics contrast with the electromechanical dynamics of synchronous machines. The former takes priority in determining the timestep for fixed-step integration methods, regardless of the effective system response's time scale. Adaptive-step integration methods, then, demonstrate that there are practical methods for simulating IBR-heavy grids without sacrificing scalability and performance.

Future research includes applying this modeling framework to simulate Electromagnetic Transients. Modeling decisions such as the treatment of frequency-dependent or distributed line parameters are of great practical and theoretical interest.

In our performance tests, we observed that we get less performance improvement as the system size increases. One reason is that the IDA off-the-shelf solver we used interprets the governing equations in fully implicit form (\ref{eq:dae-form}) and cannot take advantage of the modular structure (\ref{eq:system-dae}) of the governing equations. In our future work, we will explore the use of different numerical solvers that can take advantage of this characteristic structure and integrate dynamics of generators and other time-varying components using explicit numerical integration methods. This will require no changes to our modeling approach and only minimal changes to our modeling environment, GridKit, to interface with the new solver. 

% if added before the last page, this command can help balancing columns
%\addtolength{\textheight}{-.2cm} 

%Bibliography 
% \bibliographystyle{apalike}
% \bibliography{sample}

\printbibliography

\end{document}